\documentclass[12pt,a4paper]{article}

\usepackage[margin=1in]{geometry}
\usepackage{amsmath,amssymb}
\usepackage{enumitem}
\usepackage{titlesec}
\usepackage{setspace}

\usepackage{tikz}

\newcommand*\diag{\operatorname{diag}}

\titleformat{\section}
  {\large\bfseries}{\thesection.}{0.5em}{}

\titleformat{\subsection}
  {\normalsize\bfseries}{\thesubsection}{0.5em}{}

\title{\textbf{The Geometric Essence of Inertial Motion}}

\author{
Hong-Tu Wu\\
Independent Researcher\\
\texttt{htwu.sci@gmail.com}
}
\date{}

\begin{document}

\maketitle

\begin{abstract}
We investigate the geometric essence of inertial motion by starting from finite actions of kinematical groups rather than from spacetime metrics or Lie algebras. We first derive the finite fractional-linear transformations associated with the de Sitter and anti-de Sitter groups, and obtain their infinitesimal generators and Lie algebras. By reading off the corresponding coset representatives from these finite actions, we construct the Maurer–Cartan forms and determine the associated geometric structures, including coframes, connections, torsion, and curvature. Through group contractions, this approach is extended to the other kinematical groups, yielding six classes of homogeneous spacetime geometries associated with nine kinematical groups. We then define inertial motion geometrically by requiring the components of the local velocity to be parallel transported along a particle trajectory with respect to the induced connection. Remarkably, in the corresponding Beltrami coordinates, the inertial trajectories of all nine kinematical groups take the form of spatial uniform straight-line motion. This result reveals a common kinematical feature underlying these distinct homogeneous spacetime geometries and illustrates how inertial motion can be understood directly from group actions and their associated geometric structures.
\end{abstract}


\section*{Introduction}

The classification of possible kinematics provides a natural starting point for investigating the relationship between inertial motion and spacetime symmetry. In their seminal work, Bacry and Lévy-Leblond systematically classified possible kinematics under a set of physically motivated assumptions. Their classification includes the de Sitter, anti-de Sitter and Poincaré groups, as well as several non-relativistic kinematical groups related through Lie algebra contractions \cite{Bacry1968}. This classification shows that inertial transformations and their associated group structures are not specific to any single spacetime kinematics. Earlier work by Zhang and Zhou also investigated possible kinematics from a geometric perspective, focusing on spacetime manifolds and the existence of inertial reference frames \cite{ZhangZhou1982}.

Each of these ten-dimensional kinematical groups admits a six-dimensional isotropy subgroup, giving rise to a four-dimensional homogeneous spacetime through the corresponding coset construction. In this work, we refer to such spacetimes as maximally symmetric spacetimes, in the sense that their symmetry groups attain the maximal possible dimension, namely ten, for four-dimensional kinematical spacetimes. This notion does not require a non-degenerate spacetime metric and therefore also accommodates geometries with degenerate metrics. This relationship between kinematical groups and homogeneous spacetime geometries has been investigated from different perspectives. In particular, Guo and collaborators developed the Beltrami model of de Sitter spacetime and studied its inertial-type coordinates, observers and particle motions \cite{Guo2004Beltrami,Guo2004CosmologicalConstant,Guo2005Beltrami}. Their subsequent studies further explored the Newton--Hooke limit and the corresponding inertial-type motions \cite{Huang2007NewtonHooke}. A systematic geometric study of possible kinematics was later presented by Huang and collaborators, who investigated the spacetime geometries associated with different kinematical algebras through contraction methods \cite{Huang2012Geometries}.

Most of these studies investigate inertial motion in terms of the geometric structures of spacetime, particularly the spacetime metric and its associated geometric quantities. Although spacetime geometry provides a natural framework for describing particle motion, it does not directly address whether inertial motion can be determined from spacetime symmetry itself. These developments therefore suggest a natural question: is there an intrinsic relationship between inertial motion and the symmetry of spacetime? More specifically, is inertial motion fundamentally connected with the maximal symmetry of the homogeneous spacetimes associated with kinematical groups? This question provides the original motivation for the present work. Einstein had already pointed out a conceptual difficulty in the principle of inertia, noting that its formulation involves an ``argument in a circle'' \cite[p.~61]{Einstein1922MeaningRelativity}. The question of the origin of inertia was subsequently investigated from different perspectives. In particular, Guo et al. explored this question within the framework of de Sitter-invariant special relativity and proposed a connection between the cosmological constant and the origin of inertia \cite{Guo2004OriginInertia}. Guo further revisited this issue in the context of a closed universe, investigating how de Sitter symmetry could provide a basis for inertial systems without Einstein's ``argument in a circle'' \cite{Guo2007InertiaClosedUniverse}.

The present work adopts a group-theoretic approach to the geometric characterization of inertial motion. Rather than taking the spacetime metric or the Lie algebra as the starting point, we begin with the finite transformations of kinematical groups. This provides a direct route from group transformations to the homogeneous spacetimes on which they act. The geometric construction in this work is based on coset representatives, an approach that has been used in previous studies to investigate homogeneous spacetime geometries associated with kinematical symmetries, particularly in the non-relativistic setting \cite{FigueroaOFarrill2019,Grosvenor2018}. While these studies explore the geometric structures arising from coset constructions, our approach starts directly from the finite group transformations, identifies the corresponding coset representatives, and uses the associated Maurer--Cartan forms to construct the geometric structures of the homogeneous spacetimes.

The geometric structures are then constructed from the Maurer--Cartan forms. In this way, the coframe and the corresponding connection, together with their torsion and curvature, can be obtained directly from the group structure. This approach is particularly relevant because the homogeneous spacetimes associated with different kinematical groups do not necessarily admit non-degenerate invariant metrics. In such cases, the usual metric-based procedure does not, in general, determine a unique compatible connection. By contrast, the group-induced geometric structures provide a unified framework that does not require a non-degenerate metric as its starting point. We further employ contractions of the finite group actions to obtain the corresponding structures for other kinematical groups. Finally, the resulting coframes and connections are used to formulate the inertial motion equations through the parallel transport of velocity components in the associated local frames.

The remainder of this paper is organized as follows. Section 1 derives the finite fractional-linear transformations of the de Sitter and anti-de Sitter groups and investigates their infinitesimal generators, Lie algebras and coset representatives. Section 2 constructs the invariant metrics and connections associated with these group actions, and examines the compatibility between the connections and the metrics. Section 3 extends the group-action approach to other kinematical groups through appropriate contractions. The corresponding coset representatives, Maurer--Cartan forms and geometric structures are then obtained for each of the resulting kinematical groups. Section 4 develops a geometric definition of inertial motion based on the parallel transport of velocity components in the associated local frames. The resulting equations of motion are derived, and the geometric interpretation of inertial trajectories is discussed. Finally, Section 5 concludes the paper. The derivation of the finite fractional-linear transformations is provided in Appendix A.

\section{de Sitter and Anti-de Sitter Group Actions}

\subsection{Finite Fractional-Linear Transformations}

In a five-dimensional linear space with coordinates 
\[
\xi = (\xi^\mu, \xi^4)^T, \qquad \mu = 0, 1, 2, 3,
\]
we define a family of quadratic forms $Q_\epsilon$ associated with the kinematical spacetimes as follows
\[
Q_\epsilon = \begin{pmatrix} \mathcal J & 0 \\ 0 & \epsilon \end{pmatrix}, \quad \mathcal J =  \diag(1, -1, -1, -1),  \; \epsilon = \pm 1,
\]
so that
\[
\xi^T Q_\epsilon \xi = \epsilon l^2.
\]
Here $\epsilon = -1$ corresponds to de Sitter spacetime and $\epsilon = 1$ to anti-de Sitter spacetime.

Consider a linear transformation
\[
\xi' = g \xi, \quad g = \begin{pmatrix} D & c \\ b^T & a \end{pmatrix}, 
\]
where
\[
D \in M_4(\mathbb{R}), \quad b, c \in \mathbb{R}^{4\times 1}, \quad a \in \mathbb{R}.
\]
To preserve the quadratic form $Q_\epsilon$, the transformation must satisfy
\begin{equation}\label{eq:quad}
g^T Q_\epsilon g = Q_\epsilon.
\end{equation}

We introduce projective coordinates on the four-dimensional kinematical spacetime and set 
\[
x^\mu = l \frac{\xi^\mu}{\xi^4}, \qquad \mu = 0, 1, 2, 3,
\]
where $l$ is the characteristic length appearing in the constraint equation. Thus the linear transformation in a local coordinate chart becomes
\[
x \mapsto x' = \frac{ D x + lc}{ l^{-1} b^T x + a}. 
\]

Setting $x_0 = l D^{-1} c$ and solving Eq. \eqref{eq:quad}, we obtain
\begin{equation}\label{eq:finite-trans}
\begin{aligned}
x \mapsto x' &= \sigma^{1/2}_\epsilon(x_0)\sigma^{-1}_\epsilon(x_0, x) D (x + x_0), \\
D &= L \left[ I - \frac{\epsilon l^{-2} x_0 x_0{}^T \mathcal J}{\sigma^{1/2}_\epsilon(x_0) \left( 1 + \sigma^{1/2}_\epsilon(x_0) \right) } \right], \quad L \in SO(1, 3),
\end{aligned} 
\end{equation}
where $\sigma_\epsilon(x_0) = 1 + \epsilon l^{-2} x_0{}^T \mathcal J x_0$ and $\sigma_\epsilon(x_0, x) = 1 - \epsilon l^{-2} x_0{}^T \mathcal J x$. A detailed derivation of this transformation is provided in Appendix A.

Throughout this work, we consider the local coordinate chart in the region
\[
\mathcal U_\epsilon=\{x\in\mathbb R^4\mid \sigma_\epsilon(x)>0\},
\qquad \epsilon=\pm1,
\]
and take \(\sigma_\epsilon^{1/2}(x)\) to denote its positive branch. The transformation parameter \(x_0\) is also restricted to \(\mathcal U_\epsilon\), and the corresponding finite transformation is defined only at points where \(\sigma_\epsilon(x_0,x)\neq0\).

\subsection{Infinitesimal Generators and Lie Algebras}

To identify the infinitesimal structure of the finite transformations obtained above, we consider the transformations in a neighborhood of the identity. 

Setting 
\[ L = I, \quad x_0{}^\mu = a^\mu, \] 
where $a^\mu$ is an infinitesimal parameter and expanding the finite transformation \eqref{eq:finite-trans} to first order in $a^\mu$, we obtain
\[ x'^\mu = x^\mu + \delta_\alpha^\mu a^\alpha + \epsilon l^{-2} \mathcal J_{\alpha\beta} a^\alpha x^\beta x^\mu + O(a^2), \] where $\alpha, \beta = 0, 1, 2, 3$.

Thus, the translation generators are
\[ P_\alpha = \left( \delta_\alpha^\mu + \epsilon l^{-2} \mathcal J_{\alpha\beta} x^\beta x^\mu \right) \frac{\partial }{\partial x^\mu}. \]

To obtain the Lorentz generators, we set 
\[ L = I + \Lambda, \quad x_0{}^\mu = 0, \]
where $\Lambda$ is an infinitesimal $4 \times 4$ matrix. Substituting this into $L^T \mathcal J L = \mathcal J$ and retaining terms to first order in $\Lambda$, we obtain 
\[ \mathcal J \Lambda + \Lambda^T \mathcal J = 0. \] 
Hence \[ \Lambda = \frac 1 2 \lambda^{\alpha\beta} M_{\alpha\beta}, \quad \lambda^{\alpha\beta} = - \lambda^{\beta\alpha}, \] where \[ \left(M_{\alpha\beta} \right)^\mu{}_\nu = \delta^\mu_\beta \mathcal J_{\alpha\nu} - \delta^\mu_\alpha \mathcal J_{\beta\nu}. \]
Substituting this into \eqref{eq:finite-trans}, we obtain
\[ x' = \left(I + \frac 1 2 \lambda^{\alpha\beta} M_{\alpha\beta} \right) x. \]
Consequently, the Lorentz generators are
\[ \mathcal L_{\alpha\beta} = (M_{\alpha\beta} )^\mu{}_\nu x^\nu \frac{\partial }{\partial x^\mu} = x_\alpha \frac{\partial }{\partial x^\beta} - x_\beta \frac{\partial }{\partial x^\alpha}, \quad x_\alpha = \mathcal J_{\alpha\nu} x^\nu. \]

The commutation relations of the generators $P_\alpha$ and $\mathcal L_{\alpha\beta}$ are given by
\[
\begin{aligned}
\left[P_\alpha, P_\beta \right] &= - \epsilon l^{-2} \mathcal L_{\alpha\beta} \\
\left[\mathcal L_{\alpha\beta}, P_\gamma \right] &= \mathcal J_{\beta \gamma} P_\alpha - \mathcal J_{\alpha\gamma} P_\beta \\
\left[\mathcal L_{\alpha\beta}, \mathcal L_{\gamma\delta} \right]&= \mathcal J_{\alpha\delta} \mathcal L_{\beta\gamma} - \mathcal J_{\alpha\gamma} \mathcal L_{\beta\delta} + \mathcal J_{\beta\gamma} \mathcal L_{\alpha\delta} - \mathcal J_{\beta\delta} \mathcal L_{\alpha\gamma}.
\end{aligned}
\]
These generators form the Lie algebra $\mathfrak{so}(1,4)$ for $\epsilon = -1$ and $\mathfrak{so}(2, 3)$ for $\epsilon = 1$, corresponding to de Sitter and anti-de Sitter kinematics, respectively.

\subsection{Coset Representatives of Group Actions}

The finite transformations derived in the preceding section can be used to parametrize the elements of the kinematical group directly in terms of four-dimensional spacetime coordinates and Lorentz transformations.

Let \(g(x,L)\) denote the five-dimensional matrix obtained by replacing \(x_0\) with \(x\) in the expressions derived in Appendix A, where \(L\in SO(1,3)\). Thus, each group element is parametrized by four spacetime coordinates \(x^\mu\) and six independent parameters specifying the Lorentz transformation \(L\).

Let \(H\) denote the Lorentz subgroup of the kinematical group. Its elements are given by
\[
g(0,L)=
\begin{pmatrix}
L&0\\
0&1
\end{pmatrix}.
\]
Since
\[
g(0,L)\cdot 0=0,
\]
\(H\) is the stabilizer subgroup of the origin. On the other hand, setting \(L=I\), we obtain
\[
g(x,I)\cdot 0=x.
\]
Consequently, \(g(x,I)\) provides a representative of the coset associated with the spacetime point \(x\) in the homogeneous space \(G/H\).

The general group element admits the factorization
\[
g(x,L)=g(0,L)g(x,I).
\]
Moreover, its inverse is given by
\[
g^{-1}(x,L)=g(-x,I)g(0,L^{-1}).
\]
These relations follow directly from the five-dimensional matrix representation. They show how the spacetime coordinates and the Lorentz subgroup parameters enter the group elements.

The group multiplication is inherited directly from the five-dimensional matrix multiplication. This coset parametrization will be used in the following sections to construct the invariant geometric structures associated with the kinematical group and, ultimately, to investigate the geometric nature of inertial motion.

\section{Invariant Metrics and Connections}

\subsection{Invariant Metrics}

We determine the metric by requiring it to be invariant under the infinitesimal transformations generated by the kinematical generators. The invariance conditions are
\[
\mathcal L_{P_\alpha} g_{\mu\nu} = 0, \qquad
\mathcal L_{\mathcal L_{\alpha\beta}} g_{\mu\nu} = 0.
\]
The second condition imposes Lorentz invariance, while the first requires invariance under the translation generators \(P_\alpha\). These conditions will determine the form of the metric.

Since \(\mathcal J_{\mu\nu}\) and \(x_\mu x_\nu\) are Lorentz-covariant symmetric rank-two tensors, while \(s=\mathcal J_{\mu\nu}x^\mu x^\nu\) is a Lorentz scalar, we take the general Lorentz-covariant form of the metric to be
\[
g_{\mu\nu} = A(s)\mathcal J_{\mu\nu} + B(s)x_\mu x_\nu,
\]
where \(A(s)\) and \(B(s)\) are functions to be determined.

The invariance condition $\mathcal L_{P_\alpha} g_{\mu\nu}  = 0$ reads
\[
\begin{aligned}
0 = \mathcal L_{P_\alpha} g_{\mu\nu} =& \left(\delta_\alpha^\rho + \epsilon l^{-2} x_\alpha x^\rho \right) \frac{\partial g_{\mu\nu}}{\partial x^\rho} \\
&{}+ g_{\rho\nu} \frac{\partial \left( \delta_\alpha^\rho + \epsilon l^{-2} x_\alpha x^\rho \right)}{\partial x^\mu} + g_{\mu\rho} \frac{\partial \left( \delta_\alpha^\rho + \epsilon l^{-2} x_\alpha x^\rho \right)}{\partial x^\nu}.
\end{aligned}
\]
Substituting the general form of the metric into the invariance condition, we obtain
\[
\sigma_\epsilon(x) A' + \epsilon l^{-2} A = 0, \quad \sigma_\epsilon(x) B + \epsilon l^{-2} A = 0, \quad \sigma_\epsilon(x) B' + 2 \epsilon l^{-2} B = 0, 
\]
where primes denote differentiation with respect to $s$. 

Solving these equations gives
\[
A(s) = \frac{C_g}{\sigma_\epsilon(x)}, \quad B(s) = - \frac{\epsilon l^{-2} C_g}{\sigma_\epsilon^2(x)},
\]
where $C_g$ is nonzero constant.  Choosing $C_g = 1$ fixes the overall normalization of the metric. We thus obtain 
\[
g_{\mu\nu} = \frac{\mathcal J_{\mu\nu}}{\sigma_\epsilon(x)} - \frac{\epsilon l^{-2} x_\mu x_\nu}{\sigma_\epsilon^2(x)}.
\]
The resulting metric is invariant under both the translation and Lorentz generators throughout the region \(\mathcal U_\epsilon\).

\subsection{Invariant Connections from Coset Representatives}

Since \(g(x,I)\) is the coset representative introduced in Section 1.3, the associated Maurer--Cartan form is defined by
\[
\omega=g^{-1}(x,I)\,dg(x,I).
\]

As a \(5\times5\) matrix-valued one-form, \(\omega\) can be written in block form as
\[
\omega=
\begin{pmatrix}
\Omega & \Theta\\
\Phi^T & \lambda
\end{pmatrix}.
\]

Since \(g(x,I)\) satisfies Eq. \eqref{eq:quad}, the Maurer--Cartan form satisfies
\[
\omega^TQ_\epsilon+Q_\epsilon\omega=0.
\]
This condition gives
\[
\Omega^T\mathcal J+\mathcal J\Omega=0,
\qquad
\mathcal J\Theta+\epsilon\Phi=0,
\qquad
\lambda=0.
\]
Hence,
\[
\omega=
\begin{pmatrix}
\Omega & \Theta\\
-\epsilon\Theta^T\mathcal J & 0
\end{pmatrix},
\]
where \(\Omega\) takes values in the Lorentz algebra \(\mathfrak{so}(1,3)\), while \(\Theta\) is a four-component column of one-forms.

Differentiating the Maurer--Cartan form gives
\[
\begin{aligned}
d\omega
&=d(g^{-1})\wedge dg\\
&=-g^{-1}dg\,g^{-1}\wedge dg\\
&=-\omega\wedge\omega,
\end{aligned}
\]
where we have used
\[
d(g^{-1})=-g^{-1}(dg)g^{-1}.
\]
Thus, the Maurer--Cartan equation follows directly:
\[
d\omega+\omega\wedge\omega=0.
\]

Substituting the block decomposition of \(\omega\) into this equation, we obtain, from the upper-left and upper-right blocks,
\[
d\Omega+\Omega\wedge\Omega
-\epsilon\Theta\wedge\Theta^T\mathcal J=0,
\]
and
\[
d\Theta+\Omega\wedge\Theta=0.
\]

The second equation expresses the vanishing torsion associated with the coframe \(\Theta\) and the Lorentz connection \(\Omega\), while the first determines the curvature of \(\Omega\):
\[
R=d\Omega+\Omega\wedge\Omega
=\epsilon\Theta\wedge\Theta^T\mathcal J.
\]

Using the explicit expression of the coset representative \(g(x,I)\), we obtain the translational part and the Lorentz connection of the Maurer--Cartan form:
\[
\begin{aligned}
\Theta &= \frac 1 {l \sigma_\epsilon^{1/2}(x)} \left[ I - \frac{\epsilon l^{-2} x x^T \mathcal J}{\sigma_\epsilon^{1/2}(x) \left( 1 + \sigma_\epsilon^{1/2}(x) \right) } \right] dx, \\
\Omega &= \frac{\epsilon l^{-2}}{\sigma_\epsilon^{1/2}(x) \left( 1 + \sigma_\epsilon^{1/2}(x) \right)} \left( x dx^T \mathcal J - dx x^T \mathcal J \right).
\end{aligned}
\]
This will allow us to establish the relation between the invariant metric obtained in the preceding subsection and the coframe induced by the coset representative.

\subsection{Compatibility between Connections and Metrics}

In the preceding subsections, we obtained the invariant metric in the coordinate basis and the coframe \(\Theta\) induced by the coset representation. We now establish the relation between these two expressions and examine their compatibility with the connection \(\Omega\).

Using the explicit expression of \(\Theta\) derived in the preceding subsection, we find
\[
\begin{aligned}
g_{\mu\nu}dx^\mu\otimes dx^\nu
&=l^2\mathcal J_{\alpha\beta}
\Theta^\alpha\otimes\Theta^\beta\\
&=\frac{1}{\sigma_\epsilon(x)}
\left[
\mathcal J_{\mu\nu}
-\frac{\epsilon l^{-2}}{\sigma_\epsilon(x)}
x_\mu x_\nu
\right]
dx^\mu\otimes dx^\nu.
\end{aligned}
\]
This establishes the equivalence between the invariant metric and the metric defined by the coframe induced by the coset representative. We can therefore use the coframe expression to examine the compatibility between the connection and the metric.

In the coframe \(\Theta\), the metric \(g\) is expressed in terms of the constant matrix \(l^2\mathcal J\). We define the covariant derivatives of \(\Theta\) and \(\mathcal J\) with respect to the Lorentz connection \(\Omega\) by
\[
D\Theta=d\Theta+\Omega\wedge\Theta,
\qquad
D\mathcal J=d\mathcal J-\Omega^T\mathcal J-\mathcal J\Omega.
\]
The Maurer--Cartan equation obtained in the preceding subsection gives
\[
D\Theta=0.
\]
Moreover, since \(\mathcal J\) is constant and \(\Omega\) takes values in the Lorentz algebra \(\mathfrak{so}(1,3)\), we have
\[
D\mathcal J
=-\Omega^T\mathcal J-\mathcal J\Omega=0.
\]
Consequently,
\[
\begin{aligned}
Dg
&=l^2D\left(
\mathcal J_{\alpha\beta}
\Theta^\alpha\otimes\Theta^\beta
\right)\\
&=l^2\left[
(D\mathcal J)_{\alpha\beta}
\otimes\Theta^\alpha\otimes\Theta^\beta
+\mathcal J_{\alpha\beta}
D\Theta^\alpha\otimes\Theta^\beta
+\mathcal J_{\alpha\beta}
\Theta^\alpha\otimes D\Theta^\beta
\right]\\
&=0.
\end{aligned}
\]
Thus, the connection \(\Omega\) is compatible with the invariant metric.

\section{Contractions of Kinematical Group Actions}

In this section, we investigate the contractions of the de Sitter and anti-de Sitter group actions and the resulting kinematical structures. Our approach is to perform contractions directly at the level of finite group actions and their coset representatives, rather than starting from the corresponding Lie algebras. This allows us to examine how the finite transformations, infinitesimal generators, and geometric structures are related in the limiting kinematics.

We first consider contractions of the de Sitter and anti-de Sitter group actions, followed by contractions of the Poincaré group actions. The resulting geometric structures, including the coframes and connections, will then be examined.

\subsection{Contractions from de Sitter and anti-de Sitter Group Actions}

\subsubsection{The Limit $l \to \infty$: Poincar\'e Group Actions}

In the limit \(l\to\infty\), the finite fractional-linear transformations in Eqs. \eqref{eq:finite-trans} reduce to
\begin{equation}\label{eq:p-trans}
x'=L(x+x_0),
\end{equation}
where \(L\in SO(1,3)\) and \(x_0\in\mathbb R^{4\times 1}\). This transformation defines the finite action of the Poincaré group on Minkowski spacetime.

We now derive the infinitesimal generators of this group action. For an infinitesimal translation, setting \(L=I\) and \(x_0=a\), where \(a^\alpha\) is infinitesimal, gives
\[
x'^\mu=x^\mu+a^\mu.
\]
The corresponding translation generators are therefore
\[
P_\alpha=\frac{\partial}{\partial x^\alpha}.
\]

For infinitesimal Lorentz transformations, we write
\[
L=I+\Lambda,\qquad
\Lambda=\frac12\lambda^{\alpha\beta}M_{\alpha\beta},
\qquad
\lambda^{\alpha\beta}=-\lambda^{\beta\alpha},
\]
where
\[
(M_{\alpha\beta})^\mu{}_\nu
=\delta^\mu_\beta\mathcal J_{\alpha\nu}
-\delta^\mu_\alpha\mathcal J_{\beta\nu}.
\]
The corresponding Lorentz generators are
\[
\mathcal L_{\alpha\beta}
=(M_{\alpha\beta})^\mu{}_\nu x^\nu \frac{\partial}{\partial x^\mu}
=x_\alpha \frac{\partial}{\partial x^\beta} - x_\beta \frac{\partial}{\partial x^\alpha},
\]
with \(x_\alpha=\mathcal J_{\alpha\nu}x^\nu\).

The generators satisfy the commutation relations
\[
\left[P_\alpha,P_\beta\right]=0,
\]
\[
\left[\mathcal L_{\alpha\beta},P_\gamma\right]
=\mathcal J_{\beta\gamma}P_\alpha
-\mathcal J_{\alpha\gamma}P_\beta,
\]
and
\[
\begin{aligned}
\left[\mathcal L_{\alpha\beta},
\mathcal L_{\gamma\delta}\right]
={}&\mathcal J_{\alpha\delta}\mathcal L_{\beta\gamma}
-\mathcal J_{\alpha\gamma}\mathcal L_{\beta\delta}\\
&+\mathcal J_{\beta\gamma}\mathcal L_{\alpha\delta}
-\mathcal J_{\beta\delta}\mathcal L_{\alpha\gamma}.
\end{aligned}
\]
These commutation relations constitute the Poincaré algebra \(\mathfrak{iso}(1,3)\).

\subsubsection{The Limit $c \to 0$: Para-Poincar\'e Kinematics}

We now consider the limit \(c\to0\) of the finite fractional-linear transformations in Eqs. \eqref{eq:finite-trans}. We introduce the temporal coordinate \(t\) through
\[
x^0=ct,
\]
and decompose the Lorentz matrix as
\[
L=
\begin{pmatrix}
s&u^TO\\
u&D_{\mathrm L}
\end{pmatrix},
\]
where
\[
s=\sqrt{1+u^Tu},\qquad
D_{\mathrm L}=\left(I+\frac{uu^T}{s+1}\right)O,
\qquad O\in SO(3).
\]
Here \(D_{\mathrm L}\) denotes the spatial block of the Lorentz matrix \(L\), and is distinct from the matrix \(D\) appearing in the original fractional-linear transformation.

Writing
\[
T=t+t_0,\qquad
\boldsymbol X=\boldsymbol x+\boldsymbol x_0,
\]
the finite transformations can be expressed as
\begin{equation}\label{eq:finite-trans01}
\begin{aligned}
t'={}&
\frac{\sigma_\epsilon^{1/2}(x_0)}
{\sigma_\epsilon(x_0,x)}
\Bigg[
s\left(
T-\frac{\epsilon l^{-2}t_0
(c^2t_0T-\boldsymbol x_0^T\boldsymbol X)}
{\sigma_\epsilon^{1/2}(x_0)
[1+\sigma_\epsilon^{1/2}(x_0)]}
\right)\\
&\qquad+\frac{1}{c}u^TO
\left(
\boldsymbol X-\frac{\epsilon l^{-2}\boldsymbol x_0
(c^2t_0T-\boldsymbol x_0^T\boldsymbol X)}
{\sigma_\epsilon^{1/2}(x_0)
[1+\sigma_\epsilon^{1/2}(x_0)]}
\right)
\Bigg],
\\[2mm]
\boldsymbol x'={}&
\frac{\sigma_\epsilon^{1/2}(x_0)}
{\sigma_\epsilon(x_0,x)}
\Bigg[
cu\left(
T-\frac{\epsilon l^{-2}t_0
(c^2t_0T-\boldsymbol x_0^T\boldsymbol X)}
{\sigma_\epsilon^{1/2}(x_0)
[1+\sigma_\epsilon^{1/2}(x_0)]}
\right)\\
&\qquad+D_{\mathrm L}
\left(
\boldsymbol X-\frac{\epsilon l^{-2}\boldsymbol x_0
(c^2t_0T-\boldsymbol x_0^T\boldsymbol X)}
{\sigma_\epsilon^{1/2}(x_0)
[1+\sigma_\epsilon^{1/2}(x_0)]}
\right)
\Bigg].
\end{aligned}
\end{equation}

To take the limit \(c\to0\), we rescale the parameter \(u\) according to
\[
u=c\boldsymbol \beta,
\]
where \(\boldsymbol \beta\in\mathbb R^{3\times 1}\) remains finite. Consequently,
\[
s\longrightarrow1,\qquad
D_{\mathrm L}\longrightarrow O.
\]
Furthermore,
\[
\sigma_\epsilon(x_0)\longrightarrow
1-\epsilon l^{-2}\boldsymbol x_0^T\boldsymbol x_0,
\qquad
\sigma_\epsilon(x_0,x)\longrightarrow
1+\epsilon l^{-2}\boldsymbol x_0^T\boldsymbol x.
\]

For convenience, we define
\[
\rho_0=
\sqrt{1-\epsilon l^{-2}\boldsymbol x_0^T\boldsymbol x_0},
\qquad
q_0=1+\epsilon l^{-2}\boldsymbol x_0^T\boldsymbol x.
\]
The limiting transformations of the temporal and spatial coordinates are therefore
\begin{equation}\label{eq:p'-trans-t}
\boxed{
t'=\frac{\rho_0}{q_0}
\left[
T+
\left(
\boldsymbol \beta^TO+
\frac{\epsilon l^{-2}(t_0+\boldsymbol \beta^TO\boldsymbol x_0)}
{\rho_0(1+\rho_0)}
\boldsymbol x_0^T
\right)\boldsymbol X
\right],
}
\end{equation}
and
\begin{equation}\label{eq:p'-trans-sp}
\boxed{
\boldsymbol x'=
\frac{\rho_0}{q_0}
O\left(
\boldsymbol X+
\frac{\epsilon l^{-2}\boldsymbol x_0
(\boldsymbol x_0^T\boldsymbol X)}
{\rho_0(1+\rho_0)}
\right).
}
\end{equation}

We next derive the infinitesimal generators of the limiting group action. For an infinitesimal time translation, setting
\[
t_0=a^0,\qquad
\boldsymbol x_0=0,\qquad
\boldsymbol \beta=0,\qquad O=I,
\]
gives
\[
t'=t+a^0,\qquad \boldsymbol x'=\boldsymbol x.
\]
The corresponding generator is
\[
H=\frac{\partial}{\partial t}.
\]

For an infinitesimal spatial translation, we set
\[
t_0=0,\qquad
\boldsymbol x_0=\boldsymbol a,\qquad
\boldsymbol \beta=0,\qquad O=I,
\]
where \(\boldsymbol a\) is infinitesimal. Retaining terms to first order in \(\boldsymbol a\), we obtain
\[
t'=t-\epsilon l^{-2}t\,\boldsymbol a^T\boldsymbol x,
\]
\[
\boldsymbol x'
=\boldsymbol x+\boldsymbol a
-\epsilon l^{-2}\boldsymbol x
(\boldsymbol a^T\boldsymbol x).
\]
Thus, the spatial translation generators are
\[
P_i=
\left(\delta_i{}^j-\epsilon l^{-2}x^ix^j\right)
\frac{\partial}{\partial x^j}
-\epsilon l^{-2}t x^i\frac{\partial}{\partial t}.
\]

For infinitesimal transformations generated by \(\boldsymbol \beta\), setting
\[
t_0=0,\qquad
\boldsymbol x_0=0,\qquad O=I,
\]
and retaining terms linear in \(\boldsymbol \beta\), gives
\[
t'=t+\boldsymbol \beta^T\boldsymbol x,\qquad
\boldsymbol x'=\boldsymbol x.
\]
The corresponding generators are
\[
B_i=x^i\frac{\partial}{\partial t}.
\]

Finally, infinitesimal spatial rotations are obtained by setting
\[
O=I+\omega,\qquad \omega^T=-\omega,
\]
with \(t_0=0\), \(\boldsymbol x_0=0\), and \(\beta=0\). The rotation generators are
\[
J_{ij}
=x^j\frac{\partial}{\partial x^i}
-x^i\frac{\partial}{\partial x^j}.
\]

The resulting generators satisfy the following commutation relations:
\[
\begin{aligned}
\left[H,P_i\right]&=-\epsilon l^{-2}B_i,
&
[H,B_i]&=0,
&
[H,J_{ij}]&=0,
\\
[P_i,P_j]&=-\epsilon l^{-2}J_{ij},
&
[P_i,B_j]&=\delta_{ij}H,
&
[B_i,B_j]&=0,
\\
[J_{ij},P_k]
&=\delta_{ik}P_j-\delta_{jk}P_i,
&
[J_{ij},B_k]
&=\delta_{ik}B_j-\delta_{jk}B_i,
\\
[J_{ij},J_{kl}]
&=\delta_{ik}J_{jl}
-\delta_{il}J_{jk}
-\delta_{jk}J_{il}
+\delta_{jl}J_{ik}.
\end{aligned}
\]

These commutation relations constitute two para-Poincaré algebras, distinguished by the sign of \(\epsilon\). We denote them by \(\mathfrak{p}'_\epsilon\), where \(\epsilon=\pm1\).

\subsubsection{The Joint Limit $l, c \to \infty$ with $l/c = \tau$: Newton-Hooke Kinematics}

We now consider the joint limit
\[
l,c\to\infty,\qquad \frac{l}{c}=\tau,
\]
where \(\tau\) is kept finite. Starting from the temporal and spatial components of the finite transformations \eqref{eq:finite-trans01} obtained in the preceding subsection, we set
\[
u=\frac{\boldsymbol v}{c},\qquad l=c\tau,
\]
where \(\boldsymbol v\) is kept finite.

In this limit,
\[
s=\sqrt{1+\frac{\boldsymbol v^T\boldsymbol v}{c^2}}\longrightarrow 1,
\qquad
D_{\mathrm L}\longrightarrow O,
\qquad
cu=\boldsymbol v,
\qquad
\frac{1}{c}u^TO\longrightarrow 0.
\]
Furthermore, the factors appearing in the fractional-linear transformations become
\[
\sigma_\epsilon^{1/2}(x_0)\longrightarrow
\rho=\sqrt{1+\frac{\epsilon t_0^2}{\tau^2}},
\]
and
\[
\sigma_\epsilon(x_0,x)\longrightarrow
q=1-\frac{\epsilon t_0t}{\tau^2}.
\]

The correction term involving \(c^2t_0T-\boldsymbol x_0^T\boldsymbol X\) has the limit
\[
\epsilon l^{-2}
\left(c^2t_0T-\boldsymbol x_0^T\boldsymbol X\right)
\longrightarrow
\frac{\epsilon t_0T}{\tau^2}.
\]
Consequently, the finite transformations reduce to
\begin{equation}\label{eq:n-trans-t}
\boxed{
t'=\frac{T}{q},
}
\end{equation}
and
\begin{equation}\label{eq:n-trans-sp}
\boxed{
\boldsymbol x'
=\frac{1}{q}
\left[
\boldsymbol vT+\rho O\boldsymbol X
-\frac{\epsilon t_0T}{\tau^2(1+\rho)}
O\boldsymbol x_0
\right],
}
\end{equation}
where
\[
T=t+t_0,\qquad
\boldsymbol X=\boldsymbol x+\boldsymbol x_0,
\]
and
\[
\rho=\sqrt{1+\frac{\epsilon t_0^2}{\tau^2}},
\qquad
q=1-\frac{\epsilon t_0t}{\tau^2}.
\]

We next derive the infinitesimal generators of these transformations. For an infinitesimal time translation, we set
\[
t_0=a^0,\qquad
\boldsymbol x_0=0,\qquad
\boldsymbol v=0,\qquad O=I,
\]
where \(a^0\) is infinitesimal. To first order, the transformations become
\[
t'=t+a^0\left(1+\frac{\epsilon t^2}{\tau^2}\right),
\qquad
\boldsymbol x'=\boldsymbol x+
\frac{\epsilon a^0t}{\tau^2}\boldsymbol x.
\]
Thus, the time-translation generator is
\[
H=
\left(1+\frac{\epsilon t^2}{\tau^2}\right)\frac{\partial}{\partial t}
+\frac{\epsilon t}{\tau^2}x^i \frac{\partial}{\partial x^i}.
\]

For infinitesimal spatial translations, setting
\[
t_0=0,\qquad
\boldsymbol x_0=\boldsymbol a,\qquad
\boldsymbol v=0,\qquad O=I
\]
gives
\[
t'=t,\qquad \boldsymbol x'=\boldsymbol x+\boldsymbol a.
\]
The corresponding generators are therefore
\[
P_i=\frac{\partial}{\partial x^i}.
\]

For infinitesimal boosts, we set
\[
t_0=0,\qquad
\boldsymbol x_0=0,\qquad
O=I,
\]
and take \(\boldsymbol v\) to be infinitesimal. We obtain
\[
t'=t,\qquad
\boldsymbol x'=\boldsymbol x+\boldsymbol v t,
\]
so that the boost generators are
\[
K_i=t \frac{\partial}{\partial x^i}.
\]

Finally, writing an infinitesimal spatial rotation as
\[
O=I+\omega,\qquad \omega^T=-\omega,
\]
yields the rotation generators
\[
J_{ij}=x^j \frac{\partial}{\partial x^i} - x^i \frac{\partial}{\partial x^j}.
\]

The nonvanishing commutation relations among these generators are
\[
[H,P_i]=-\frac{\epsilon}{\tau^2}K_i,
\qquad
[H,K_i]=P_i,
\]
\[
[J_{ij},P_k]
=\delta_{ik}P_j-\delta_{jk}P_i,
\]
\[
[J_{ij},K_k]
=\delta_{ik}K_j-\delta_{jk}K_i,
\]
and
\[
[J_{ij},J_{kl}]
=\delta_{ik}J_{jl}
-\delta_{il}J_{jk}
-\delta_{jk}J_{il}
+\delta_{jl}J_{ik}.
\]
All remaining commutators vanish:
\[
[H,J_{ij}]=0,\qquad
[P_i,P_j]=[P_i,K_j]=[K_i,K_j]=0.
\]

These commutation relations define the two Newton–Hooke algebras, denoted by \(\mathfrak n_\epsilon\) (\(\epsilon=\pm1\)), which arise from the joint contraction of the de Sitter and anti-de Sitter group actions.

\subsection{Contractions from Poincar\'e Group Actions}

\subsubsection{The Limit $c \to 0$: Carroll Kinematics}

We now consider the limit \(c\to0\) of the finite Poincar\'e group action. Using the block decomposition of the Lorentz matrix introduced above and writing \(x^0 = ct\), we decompose the action 
\[
x'=L(x+x_0)
\]
into its temporal and spatial components:
\begin{equation}\label{eq:poin-temp}
t' = sT+\frac{1}{c}u^TO\boldsymbol X,
\end{equation}
and
\begin{equation}\label{eq:poin-spat}
\boldsymbol x' = cuT+D_{\mathrm L}\boldsymbol X.
\end{equation}
Here 
\[
T=t+t_0,\qquad
\boldsymbol X=\boldsymbol x+\boldsymbol x_0.
\]

To take the limit \(c\to0\), we set
\[
u=c\boldsymbol\beta,
\]
where \(\boldsymbol\beta\) is kept finite. Then
\[
s=\sqrt{1+c^2\boldsymbol\beta^T\boldsymbol\beta}
\longrightarrow1,
\]
and
\[
D_{\mathrm L}
=
\left(
I+\frac{c^2\boldsymbol\beta\boldsymbol\beta^T}{s+1}
\right)O
\longrightarrow O.
\]
At the same time,
\[
\frac{1}{c}u^TO=\boldsymbol\beta^TO,
\qquad
cu=c^2\boldsymbol\beta\longrightarrow0.
\]
Therefore, the finite transformations become
\begin{equation}\label{eq:c-trans-t}
\boxed{
t'=T+\boldsymbol\beta^TO\boldsymbol X,
}
\end{equation}
and
\begin{equation}\label{eq:c-trans-sp}
\boxed{
\boldsymbol x'=O\boldsymbol X.
}
\end{equation}
Equivalently,
\[
t'=t+t_0+\boldsymbol\beta^TO
(\boldsymbol x+\boldsymbol x_0),
\qquad
\boldsymbol x'
=O(\boldsymbol x+\boldsymbol x_0).
\]

We now derive the infinitesimal generators. For an infinitesimal time translation,
\[
t_0=a^0,\qquad
\boldsymbol x_0=0,\qquad
\boldsymbol\beta=0,\qquad
O=I,
\]
we have
\[
t'=t+a^0,\qquad
\boldsymbol x'=\boldsymbol x,
\]
which gives
\[
H=\frac{\partial}{\partial t}.
\]

For an infinitesimal spatial translation,
\[
t_0=0,\qquad
\boldsymbol x_0=\boldsymbol a,\qquad
\boldsymbol\beta=0,\qquad
O=I,
\]
we obtain
\[
t'=t,\qquad
\boldsymbol x'=\boldsymbol x+\boldsymbol a,
\]
and hence
\[
P_i=\frac{\partial}{\partial x^i}.
\]

For an infinitesimal Carroll boost, we set
\[
t_0=0,\qquad
\boldsymbol x_0=0,\qquad
O=I,
\]
and take \(\boldsymbol\beta\) to be infinitesimal. Then
\[
t'=t+\boldsymbol\beta^T\boldsymbol x,
\qquad
\boldsymbol x'=\boldsymbol x,
\]
so that
\[
B_i=x^i\frac{\partial}{\partial t}.
\]

Finally, for an infinitesimal spatial rotation,
\[
O=I+\omega,\qquad \omega^T=-\omega,
\]
the rotation generators are
\[
J_{ij}
=x^j\frac{\partial}{\partial x^i}
-x^i\frac{\partial}{\partial x^j}.
\]

The nonvanishing commutation relations are
\[
[P_i,B_j]=\delta_{ij}H,
\]
\[
[J_{ij},P_k]
=\delta_{ik}P_j-\delta_{jk}P_i,
\]
\[
[J_{ij},B_k]
=\delta_{ik}B_j-\delta_{jk}B_i,
\]
and
\[
[J_{ij},J_{kl}]
=\delta_{ik}J_{jl}
-\delta_{il}J_{jk}
-\delta_{jk}J_{il}
+\delta_{jl}J_{ik}.
\]
All remaining commutators vanish:
\[
[H,P_i]=[H,B_i]=[H,J_{ij}]=0,
\qquad
[P_i,P_j]=[B_i,B_j]=0.
\]

These commutation relations define the Carroll algebra.

\subsubsection{The Limit $c \to \infty$: Galilean Kinematics}

We now consider the limit \(c\to\infty\). As in the preceding subsection, we write
\[
x^0=ct
\]
and use the temporal component \eqref{eq:poin-temp} and spatial component \eqref{eq:poin-spat} obtained above.

To take the limit \(c\to\infty\), we set
\[
u=\frac{\boldsymbol v}{c},
\]
where \(\boldsymbol v\) is kept finite. Then
\[
s=\sqrt{1+\frac{\boldsymbol v^T\boldsymbol v}{c^2}}
\longrightarrow1,
\]
and
\[
D_{\mathrm L}
=
\left(
I+\frac{\boldsymbol v\boldsymbol v^T}
{c^2(s+1)}
\right)O
\longrightarrow O.
\]
At the same time,
\[
\frac{1}{c}u^TO
=\frac{\boldsymbol v^TO}{c^2}
\longrightarrow0,
\qquad
cu=\boldsymbol v.
\]
Therefore, the finite transformations reduce to
\begin{equation}\label{eq:g-trans-t}
\boxed{
t'=T,
}
\end{equation}
and
\begin{equation}\label{eq:g-trans-sp}
\boxed{
\boldsymbol x'
=\boldsymbol vT+O\boldsymbol X.
}
\end{equation}
Equivalently,
\[
t'=t+t_0,
\qquad
\boldsymbol x'
=\boldsymbol v(t+t_0)
+O(\boldsymbol x+\boldsymbol x_0).
\]

We next derive the infinitesimal generators. For an infinitesimal time translation,
\[
t_0=a^0,\qquad
\boldsymbol x_0=0,\qquad
\boldsymbol v=0,\qquad
O=I,
\]
we have
\[
t'=t+a^0,\qquad
\boldsymbol x'=\boldsymbol x,
\]
which gives
\[
H=\frac{\partial}{\partial t}.
\]

For an infinitesimal spatial translation,
\[
t_0=0,\qquad
\boldsymbol x_0=\boldsymbol a,\qquad
\boldsymbol v=0,\qquad
O=I,
\]
we obtain
\[
t'=t,\qquad
\boldsymbol x'=\boldsymbol x+\boldsymbol a,
\]
and hence
\[
P_i=\frac{\partial}{\partial x^i}.
\]

For an infinitesimal Galilean boost, we set
\[
t_0=0,\qquad
\boldsymbol x_0=0,\qquad
O=I,
\]
and take \(\boldsymbol v\) to be infinitesimal. Then
\[
t'=t,\qquad
\boldsymbol x'=\boldsymbol x+\boldsymbol vt,
\]
so that
\[
K_i=t\frac{\partial}{\partial x^i}.
\]

Finally, for an infinitesimal spatial rotation,
\[
O=I+\omega,\qquad \omega^T=-\omega,
\]
the rotation generators are
\[
J_{ij}
=x^j\frac{\partial}{\partial x^i}
-x^i\frac{\partial}{\partial x^j}.
\]

The nonvanishing commutation relations are
\[
[H,K_i]=P_i,
\]
\[
[J_{ij},P_k]
=\delta_{ik}P_j-\delta_{jk}P_i,
\]
\[
[J_{ij},K_k]
=\delta_{ik}K_j-\delta_{jk}K_i,
\]
and
\[
[J_{ij},J_{kl}]
=\delta_{ik}J_{jl}
-\delta_{il}J_{jk}
-\delta_{jk}J_{il}
+\delta_{jl}J_{ik}.
\]
All remaining commutators vanish:
\[
[H,P_i]=[H,J_{ij}]=0,
\qquad
[P_i,P_j]=[P_i,K_j]=[K_i,K_j]=0.
\]

These commutation relations define the Galilei algebra.

\subsection{Coset Representatives and Geometric Structures of the Contracted Kinematics}

In this section, we investigate the geometric structures of the contracted kinematical groups by first identifying their coset representatives from the contraction limits of the finite fractional-linear transformations derived in the previous section. The corresponding Maurer--Cartan forms then provide a unified basis for determining the connections, torsion and curvature, allowing us to compare the geometric structures associated with different kinematical groups.

\subsubsection{Coset Representatives}

The coset representatives are determined by the corresponding finite group actions.

\paragraph{Poincar\'e group.} 

For the finite Poincar\'e group action defined in Eq. \eqref{eq:p-trans}, the coset representative is given by
\[
g_{p}(x) = \begin{pmatrix} I & l^{-1} x \\ 0 & 1 \end{pmatrix}.
\]
The isotropy subgroup $H_p$ of the Poincar\'e group is $SO(1, 3)$.

\paragraph{para-Poincar\'e group.}

For the finite para-Poincar\'e group action defined in Eqs. \eqref{eq:p'-trans-t} and \eqref{eq:p'-trans-sp}, the coset representative is given by
\[
g_{p'}(t, \boldsymbol x) = \begin{pmatrix} 1 & \dfrac{\epsilon t \boldsymbol x^T}{\tau l r (1 + r)} & \dfrac t {\tau r} \\ \boldsymbol 0 & I + \dfrac{\epsilon l^{-2} \boldsymbol x \boldsymbol x^T}{r (r + 1)} & \dfrac{\boldsymbol x}{l r} \\ 0 & \dfrac{\epsilon \boldsymbol x^T}{l r} & \dfrac 1 r \end{pmatrix},
\]
where \( r = \sqrt{1 - \epsilon l^{-2} \boldsymbol x^T \boldsymbol x} \). The isotropy subgroup of the para-Poincar\'e group is 
\[
H_{p'} = \left\{ \begin{pmatrix} 1 & \boldsymbol \beta^T O \\ \boldsymbol 0 & O \end{pmatrix}
\; \middle| \; O \in SO(3), \ \boldsymbol \beta \in \mathbb R^{3\times 1} \right\}.
\]

\paragraph{Newton-Hooke group.}

For the finite Newton-Hooke group action defined in Eqs. \eqref{eq:n-trans-t} and \eqref{eq:n-trans-sp}, the coset representative is given by
\[
g_{n}(t, \boldsymbol x) = \begin{pmatrix}
\dfrac 1 \rho & \boldsymbol 0^T & \dfrac t {\tau \rho} \\
-\dfrac{\epsilon t \boldsymbol x}{\tau l \rho (1 + \rho)} & I & \dfrac{\boldsymbol x}{l \rho} \\
-\dfrac{\epsilon t}{\tau \rho} & \boldsymbol 0^T & \dfrac 1 \rho
\end{pmatrix},
\]
where \(\rho = \sqrt{1 + \epsilon \tau^{-2} t^2} \). The isotropy subgroup of the Newton-Hooke group is
\[
H_n = \left\{ \begin{pmatrix} 1 & \boldsymbol 0^T \\ \boldsymbol v & O \end{pmatrix} 
\; \middle| \; O \in SO(3), \ \boldsymbol v \in \mathbb R^{3 \times 1} \right\}.
\]

\paragraph{Carroll group.}

For the finite Carroll group action defined in Eqs. \eqref{eq:c-trans-t} and \eqref{eq:c-trans-sp}, the coset representative is given by
\[
g_{c}(t,\boldsymbol x)=
\begin{pmatrix}
1 & \boldsymbol 0^T & \tau^{-1}t\\
\boldsymbol 0 & I & l^{-1}\boldsymbol x\\
0 & \boldsymbol 0^T & 1
\end{pmatrix}.
\]
The isotropy subgroup of the Carroll group is
\[
H_c=
\left\{
\begin{pmatrix}
1 & \boldsymbol\beta^T O\\
\boldsymbol 0 & O
\end{pmatrix}
\;\middle|\;
O\in SO(3),\ \boldsymbol\beta\in\mathbb R^{3 \times 1}
\right\}.
\]

\paragraph{Galilean group.}

For the finite Galilean group action defined in Eqs. \eqref{eq:g-trans-t} and \eqref{eq:g-trans-sp}, the coset representative is given by
\[
g_{g}(t,\boldsymbol x)=
\begin{pmatrix}
1 & \boldsymbol 0^T & \tau^{-1}t\\
\boldsymbol 0 & I & l^{-1}\boldsymbol x\\
0 & \boldsymbol 0^T & 1
\end{pmatrix}.
\]
The isotropy subgroup of the Galilean group is
\[
H_g=
\left\{
\begin{pmatrix}
1 & \boldsymbol 0^T\\
\boldsymbol v & O
\end{pmatrix}
\;\middle|\;
O\in SO(3),\ \boldsymbol v\in\mathbb R^{3 \times 1}
\right\}.
\]

\subsubsection{Maurer--Cartan Forms}

We now calculate the Maurer--Cartan forms associated with the coset representatives obtained above.

\paragraph{Poincar\'e group.}

The Maurer--Cartan form of the Poincar\'e group is given by
\[
\omega_p =g_{p}^{-1} d g_{p} = \begin{pmatrix}
0_{4\times 4} & l^{-1} dx \\
0_{1 \times 4} & 0
\end{pmatrix}.
\]

\paragraph{para-Poincar\'e group.}

The Maurer--Cartan form of the para-Poincar\'e group is given by
\[
\omega_{p'} = g_{p'}^{-1} d g_{p'} = \begin{pmatrix}
0 & \boldsymbol \eta & \eta_0 \\
\boldsymbol 0 & \boldsymbol \Omega & \boldsymbol \Theta \\
0 & \epsilon \boldsymbol \Theta^T & 0 
\end{pmatrix},
\]
where
\[
\begin{aligned}
\eta_0 &= \frac 1 {\tau r} \left( dt + \frac{\epsilon l^{-2} t}{r(r+1)} \boldsymbol x^T d \boldsymbol x \right), \\
\boldsymbol \eta &= \frac{\epsilon}{\tau l  r(1 + r)} \left(\boldsymbol x^T dt - t d\boldsymbol x^T \right), \\
\boldsymbol \Theta &= \frac 1 {lr} \left[ d\boldsymbol x + \frac{\epsilon l^{-2}}{r(1 + r)} \boldsymbol x (\boldsymbol x^T d \boldsymbol x ) \right], \\
\boldsymbol \Omega &= \frac{\epsilon l^{-2}}{r(1 + r)} \left( d \boldsymbol x \boldsymbol x^T - \boldsymbol x d\boldsymbol x^T \right).
\end{aligned}
\]

\paragraph{Newton--Hooke group.}

The Maurer--Cartan form of the Newton--Hooke group is given by
\[
\omega_n = g_n^{-1} d g_n = \begin{pmatrix}
0 & \boldsymbol 0^T & \eta_0 \\
\boldsymbol \eta & 0_{3\times 3} & \boldsymbol \Theta \\
-\epsilon \eta_0 & \boldsymbol 0^T & 0
\end{pmatrix},
\]
where
\[
\begin{aligned}
\eta_0 & = \frac{\tau^{-1} dt}{\rho^2}, \\
\boldsymbol \eta &= \frac{\epsilon}{\tau l \rho (1 + \rho)} ( \boldsymbol x dt - t d \boldsymbol x ),\\
\boldsymbol \Theta &= \frac 1 {l\rho} \left[ d \boldsymbol x - \frac{\epsilon \tau^{-2} t}{\rho(1 + \rho)} \boldsymbol x dt \right].
\end{aligned}
\]

\paragraph{Carroll group.}

The Maurer--Cartan form of the Carroll group is given by
\[
\omega_c = g_c^{-1} dg_c = \begin{pmatrix}
0 & \boldsymbol 0^T & \tau^{-1} dt \\
\boldsymbol 0 & 0_{3\times 3} & l^{-1} d \boldsymbol x \\
0 & \boldsymbol 0^T & 0 
\end{pmatrix}.
\]

\paragraph{Galilean group.}

The Maurer--Cartan form of the Galilean group has the same
form as that of the Carroll group.

\subsubsection{Connections, Torsion and Curvature}

The connections, torsion and curvature associated with each kinematical group are determined by the corresponding Maurer--Cartan forms. Writing the Maurer--Cartan form in block matrix form,
\[
\omega=
\begin{pmatrix}
\Omega&\Theta\\
\Phi&\lambda
\end{pmatrix},
\]
the Maurer--Cartan equation
\[
d\omega + \omega\wedge\omega = 0
\]
yields the relations
\[
\begin{aligned}
d\Omega&=-\Omega\wedge\Omega-\Theta\wedge\Phi,\\
d\Theta&=-\Omega\wedge\Theta-\Theta\wedge\lambda,\\
d\Phi&=-\Phi\wedge\Omega-\lambda\wedge\Phi,\\
d\lambda&=-\Phi\wedge\Theta-\lambda\wedge\lambda.
\end{aligned}
\]
Here, \(\Omega\) represents the connection, while \(\Theta\) is the coframe. The torsion and curvature are therefore given by
\[
T=d\Theta+\Omega\wedge\Theta+\Theta\wedge\lambda,
\qquad
R=d\Omega+\Omega\wedge\Omega.
\]
We now determine these geometric quantities for each kinematical group.

\paragraph{Poincar\'e group.}

The connection and coframe for the Poincar\'e group are given by
\[
\Omega_p = 0_{4\times 4}, \qquad \Theta_p = l^{-1} dx,
\]
and the corresponding torsion and curvature are
\[
T_p = 0, \qquad R_p = 0. 
\]

\paragraph{para-Poincar\'e group.}

The connection and coframe for the para-Poincar\'e group are given by
\[
\Omega_{p'} = \begin{pmatrix} 0 & \boldsymbol \eta \\ \boldsymbol 0 & \boldsymbol \Omega \end{pmatrix}, \quad \Theta_{p'} = \begin{pmatrix} \eta_0 \\ \boldsymbol \Theta \end{pmatrix},
\]
where
\[
\begin{aligned}
\eta_0 &= \frac 1 {\tau r} \left( dt + \frac{\epsilon l^{-2} t}{r(r+1)} \boldsymbol x^T d \boldsymbol x \right), \\
\boldsymbol \eta &= \frac{\epsilon}{\tau l  r(1 + r)} \left(\boldsymbol x^T dt - t d\boldsymbol x^T \right), \\
\boldsymbol \Theta &= \frac 1 {lr} \left[ d\boldsymbol x + \frac{\epsilon l^{-2}}{r(1 + r)} \boldsymbol x (\boldsymbol x^T d \boldsymbol x ) \right], \\
\boldsymbol \Omega &= \frac{\epsilon l^{-2}}{r(1 + r)} \left( d \boldsymbol x \boldsymbol x^T - \boldsymbol x d\boldsymbol x^T \right).
\end{aligned}
\]
The corresponding torsion and curvature are 
\[
T_{p'} = 0, \qquad R_{p'} = -\begin{pmatrix} 0 & \epsilon \eta_0 \wedge \boldsymbol \Theta^T \\ \boldsymbol 0 & \epsilon \boldsymbol \Theta \wedge \boldsymbol \Theta^T \end{pmatrix}.
\]

\paragraph{Newton--Hooke group.}

The connection and coframe for the Newton--Hooke group are given by
\[
\Omega_n = \begin{pmatrix} 0 & \boldsymbol 0^T \\ \boldsymbol \eta & 0_{3\times 3} \end{pmatrix}, \quad \Theta_n = \begin{pmatrix} \eta_0 \\ \boldsymbol \Theta \end{pmatrix}, 
\]
where
\[
\begin{aligned}
\eta_0 &= \frac{\tau^{-1} dt}{\rho^2}, \\
\boldsymbol \eta &= \frac{\epsilon}{\tau l \rho (1 + \rho)} (\boldsymbol x dt - t d \boldsymbol x), \\
\boldsymbol \Theta &= \frac 1 {l \rho} \left[ d \boldsymbol x - \frac{\epsilon \tau^{-2} t }{\rho (1 + \rho)} \boldsymbol x dt \right].
\end{aligned}
\]
The corresponding torsion and curvature are
\[
T_n = 0, \quad R_n = \begin{pmatrix} 0 & \boldsymbol 0^T \\ \epsilon \boldsymbol \Theta \wedge \eta_0 & 0_{3\times 3} \end{pmatrix}.
\]

\paragraph{Carroll group.}

The connection and coframe for the Carroll group are given by
\[
\Omega_c =  0_{4\times 4}, \qquad \Theta_c = \begin{pmatrix} \tau^{-1} dt \\ l^{-1} d\boldsymbol x \end{pmatrix},
\]
and the corresponding torsion and curvature are
\[
T_c = 0, \qquad R_c = 0.
\]

\paragraph{Galilean group.}

The connection, coframe, torsion and curvature for the Galilean group have the same form as those for the Carroll group.

\section{Geometric Definition of Inertial Motion}

Having established the connections and coframes associated with the kinematical groups, we now turn to the geometric definition of inertial motion. The central idea is to characterize inertial motion through the parallel transport of the velocity components in the local frame along the particle's trajectory. This provides a direct way to derive the equations of inertial motion from the geometric structures determined by the kinematical groups.

\subsection{Inertial Motion for the Kinematical Groups}

Let \(x=x(\lambda)\) be a particle trajectory in the spacetime associated with a kinematical group, where \(\lambda\) is an affine parameter. The tangent vector to the trajectory is
\[
\dot{x}=\frac{dx}{d\lambda}.
\]
The coframe \(\Theta\) determines the components of the velocity vector in the corresponding local frame:
\[
v(\lambda)=\Theta(\dot{x}).
\]
Here, \(v\) represents the velocity vector expressed in the frame defined by the coframe.

We define inertial motion by requiring the velocity components in the local frame to be parallel transported along the trajectory. In terms of the connection \(\Omega\), this condition reads
\[
\boxed{
\frac{dv}{d\lambda}+\Omega(\dot{x})v=0.
}
\]
Substituting \(v=\Theta(\dot{x})\), we obtain the general equation governing inertial motion:
\[
\boxed{
\frac{d}{d\lambda}\bigl[\Theta(\dot{x})\bigr]
+\Omega(\dot{x})\Theta(\dot{x})=0.
}
\]
This equation provides a unified geometric definition of inertial motion for the kinematical groups. Once the corresponding connection and coframe are specified, it determines the coordinate equations of inertial motion in each case.

\paragraph{dS/AdS group.}

The inertial motion for the dS/AdS group is governed by
\[
\frac{d}{d\lambda}
\left(
\frac{1}{\sigma_\epsilon(x)}
\frac{dx}{d\lambda}
\right)=0.
\]

\paragraph{Poincar\'e group.}

The inertial motion for the Poincar\'e group is governed by
\[
\frac{d}{d\lambda}
\left(
\frac{dx}{d\lambda}
\right)=0.
\]

\paragraph{para-Poincar\'e group.}

The inertial motion for the para-Poincar\'e group is governed by
\[
\begin{aligned}
\frac{d}{d\lambda}
\left(
\frac{1}{r^2}\frac{dt}{d\lambda}
\right)&=0,\\[6pt]
\frac{d}{d\lambda}
\left(
\frac{1}{r^2}\frac{d\boldsymbol x}{d\lambda}
\right)&=0,
\end{aligned}
\]

\paragraph{Newton--Hooke group.}

The inertial motion for the Newton--Hooke group is governed by
\[
\begin{aligned}
\frac{d}{d\lambda}
\left(
\frac{1}{\rho^2}\frac{dt}{d\lambda}
\right)&=0,\\
\frac{d}{d\lambda}
\left(
\frac{1}{\rho^2}\frac{d\boldsymbol x}{d\lambda}
\right)&=0.
\end{aligned}
\]

\paragraph{Carroll group.}

The inertial motion for the Carroll group is governed by
\[
\begin{aligned}
\frac{d}{d\lambda}
\left(\frac{dt}{d\lambda}\right)&=0,\\
\frac{d}{d\lambda}
\left(\frac{d\boldsymbol x}{d\lambda}\right)&=0.
\end{aligned}
\]

\paragraph{Galilean group.}

The inertial motion for the Galilean group is governed by the same equations as those for the Carroll group.

\subsection{Geometric Interpretation of Inertial Trajectories}

The inertial motion equations obtained above lead to a remarkably simple and universal result in the corresponding Beltrami coordinates. For the de Sitter and anti-de Sitter cases, we recall that the temporal coordinate is defined by \(x^0=ct\). Accordingly, the time and spatial components of the inertial motion equations can be written with a common coordinate-dependent factor, apart from the constant factor \(c\) in the temporal component. For the other kinematical groups, the corresponding time and spatial equations likewise contain the same factor. Consequently, these equations can be integrated to give
\[
F(x)\frac{dt}{d\lambda}=C,\qquad
F(x)\frac{d\boldsymbol{x}}{d\lambda}=\boldsymbol C,
\]
where \(C\) and \(\boldsymbol C\) are integration constants, and \(F(x)\) denotes the corresponding common factor. In the de Sitter and anti-de Sitter cases, the factor \(c\) is absorbed into the constant \(C\). Since \(C \neq 0\), \(t\) can be used as a parameter along the trajectory. Eliminating the curve parameter \(\lambda\), we obtain
\[
\boxed{
\frac{d\boldsymbol{x}}{dt}
=\frac{\boldsymbol C}{C}
=\mathrm{constant}.
}
\]
Thus, for all nine kinematical groups considered here, inertial trajectories are represented by uniform straight-line motions in space:
\[
\boldsymbol{x}(t)=\boldsymbol{x}_*+\boldsymbol v t,
\]
where \(\boldsymbol v\) is a constant spatial velocity.

It is worth emphasizing that the geometric definition of inertial motion given above, in terms of parallel transport with respect to the group-induced connection, does not depend on a particular coordinate system. The simple form of the trajectories obtained here, however, reveals a special property of the Beltrami coordinates. In these coordinates, inertial motion takes the familiar form of uniform straight-line motion. This allows the Beltrami coordinate systems to be interpreted as inertial reference systems.

\section{Conclusion}

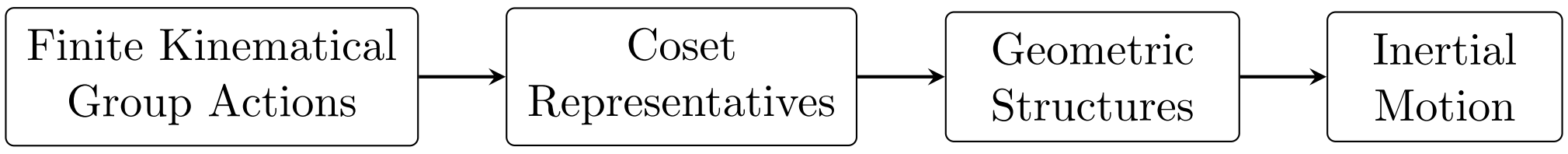
\begin{figure}[htbp]
\centering
\begin{tikzpicture}[
    process/.style={
        draw,
        rectangle,
        rounded corners=2pt,
        minimum height=1.1cm,
        align=center,
        font=\small,
        inner sep=5pt
    },
    arrow/.style={
        ->,
        >=stealth,
        thick
    }
]
\node[process, minimum width=2.8cm] (group) at (0,0)
    {Finite Kinematical\\Group Actions};

\node[process, minimum width=2.5cm] (coset) at (4.0,0)
    {Coset\\Representatives};

\node[process, minimum width=2.5cm] (geometry) at (7.5,0)
    {Geometric\\Structures};

\node[process, minimum width=2.0cm] (motion) at (10.5,0)
    {Inertial\\Motion};

\draw[arrow] (group.east) -- (coset.west);
\draw[arrow] (coset.east) -- (geometry.west);
\draw[arrow] (geometry.east) -- (motion.west);

\end{tikzpicture}
\caption{The geometric approach to inertial motion.}
\label{fig:geometric-approach}
\end{figure}

In this work, we have investigated the geometric nature of inertial motion by starting from finite kinematical group actions and proceeding towards the geometric determination of particle motion. Rather than taking the Lie algebras or spacetime metrics as the starting point, our approach begins with the finite fractional-linear transformations associated with the de Sitter and anti-de Sitter groups. The corresponding infinitesimal generators and Lie algebras are then derived from these finite transformations. The coset representatives are subsequently identified from the finite group actions and provide the basis for constructing the associated geometric structures. By taking appropriate contraction limits of the finite group actions, we further obtain the corresponding actions of different kinematical groups. Their coset representatives and Maurer--Cartan forms are then used to determine the associated connections, torsion and curvature. The overall approach adopted in this work is summarized in Fig.~\ref{fig:geometric-approach}.

The de Sitter and anti-de Sitter groups give rise to torsion-free geometries with non-vanishing curvature of opposite signs, whereas the Poincaré group corresponds to a torsion-free and flat geometry. The two para-Poincaré groups and the two Newton--Hooke groups also possess torsion-free geometries with non-vanishing curvature, with their geometric properties distinguished by the corresponding sign choices. In contrast, the Carroll and Galilean groups both lead to flat, torsion-free geometries. Nevertheless, their isotropy subgroups are different, giving rise to distinct homogeneous spacetime structures. These results demonstrate that different kinematical symmetries determine different geometric structures, while the coset representatives and Maurer--Cartan forms provide a common framework for their construction.

With these geometric structures established, we defined inertial motion by requiring the velocity components in the local frame determined by the coframe to be parallel transported along the particle's trajectory with respect to the corresponding group-induced connection. This condition yields the equations of inertial motion for all the kinematical groups considered. Thus, the inertial motion equations are obtained directly from the geometric structures associated with the finite group actions, providing a common geometric description of inertial motion across the different kinematical groups considered.

A particularly simple result emerges when these equations are expressed in the corresponding Beltrami coordinates. Despite the differences among the underlying kinematical groups and their geometric structures, the inertial trajectories in all nine cases take the same form:
\[
\boldsymbol{x}(t)=\boldsymbol{x}_*+\boldsymbol{v}t,
\qquad
\boldsymbol{v}=\mathrm{constant}.
\]
That is, inertial motion is represented by uniform straight-line motion in space. This simple coordinate expression is a special property of the Beltrami coordinate systems, whereas the geometric definition of inertial motion through parallel transport is independent of the choice of coordinates. In this sense, the Beltrami coordinates provide inertial reference systems for the kinematics considered in this work.

Beyond the geometric characterization of inertial motion, the results of this work also open up the possibility of investigating physical fields within different kinematical frameworks. In particular, all nine kinematical groups considered here contain a common rotational subgroup, $SO(3)$. The presence of this common rotational symmetry may provide a geometric starting point for describing physical fields across different kinematical frameworks. It is therefore natural to investigate whether physical fields, including electromagnetic fields, can be constructed from geometric structures associated with this rotational symmetry. Such an approach does not presuppose Lorentz invariance or a non-degenerate spacetime metric. This line of inquiry may help clarify how spacetime symmetries determine geometric structures and how these structures can provide a geometric basis for physical fields.

\section*{Acknowledgements}

I would like to express my sincere gratitude to the late Professor Guo Han-Ying, who introduced me to this field of research. His guidance opened the way for my subsequent work in this area, and his influence has remained with me ever since.

\bibliographystyle{unsrt}
\bibliography{references}

@article{Bacry1968,
  author  = {Bacry, Henri and L{\'e}vy-Leblond, Jean-Marc},
  title   = {{Possible Kinematics}},
  journal = {Journal of Mathematical Physics},
  volume  = {9},
  number  = {10},
  pages   = {1605--1614},
  year    = {1968},
  doi     = {10.1063/1.1664490}
}

@article{ZhangZhou1982,
  author  = {Zhang, Li-ning and Zhou, Zhen-long},
  title   = {{Possible Space-Time Manifolds and Kinematics}},
  journal = {Communications in Theoretical Physics},
  volume  = {1},
  number  = {3},
  pages   = {357--369},
  year    = {1982}
}

@article{Guo2004Beltrami,
  author  = {Guo, Han-Ying and Huang, Chao-Guang and Xu, Zhan and Zhou, Bin},
  title   = {{On Beltrami Model of de Sitter Spacetime}},
  journal = {Modern Physics Letters A},
  volume  = {19},
  number  = {22},
  pages   = {1701--1709},
  year    = {2004},
  doi     = {10.1142/S0217732304014033},
  eprint  = {hep-th/0311156},
  archivePrefix = {arXiv}
}

@article{Guo2004CosmologicalConstant,
  author  = {Guo, Han-Ying and Huang, Chao-Guang and Xu, Zhan and Zhou, Bin},
  title   = {{On Special Relativity with Cosmological Constant}},
  journal = {Physics Letters A},
  volume  = {331},
  number  = {1--2},
  pages   = {1--7},
  year    = {2004},
  doi     = {10.1016/j.physleta.2004.08.036}
}

@misc{Guo2004OriginInertia,
  author        = {Guo, Han-Ying and Huang, Chao-Guang and Tian, Yu and Xu, Zhan and Zhou, Bin},
  title         = {{On de Sitter Invariant Special Relativity and Cosmological Constant as Origin of Inertia}},
  year          = {2004},
  eprint        = {hep-th/0405137},
  archivePrefix = {arXiv},
  primaryClass  = {hep-th}
}

@article{Guo2005Beltrami,
  author  = {Guo, Han-Ying and Huang, Chao-Guang and Tian, Yu and Xu, Zhan and Zhou, Bin},
  title   = {{Beltrami-de Sitter Spacetime and de Sitter Invariant Special Relativity}},
  journal = {Acta Physica Sinica},
  volume  = {54},
  number  = {6},
  pages   = {2494--2504},
  year    = {2005},
  doi     = {10.7498/aps.54.2494}
}

@article{Huang2007NewtonHooke,
  author  = {Huang, Chao-Guang and Guo, Han-Ying and Tian, Yu and Xu, Zhan and Zhou, Bin},
  title   = {{Newton-Hooke Limit of Beltrami-de Sitter Spacetime, Principles of Galilei-Hooke's Relativity and Postulate on Newton-Hooke Universal Time}},
  journal = {International Journal of Modern Physics A},
  volume  = {22},
  number  = {14--15},
  pages   = {2535--2562},
  year    = {2007},
  doi     = {10.1142/S0217751X07036221},
  eprint  = {hep-th/0403013},
  archivePrefix = {arXiv}
}

@article{Huang2012Geometries,
  author  = {Huang, Chao-Guang and Tian, Yu and Wu, Xiao-Ning and Xu, Zhan and Zhou, Bin},
  title   = {{Geometries for Possible Kinematics}},
  journal = {Science China Physics, Mechanics \& Astronomy},
  volume  = {55},
  number  = {11},
  pages   = {1978--2003},
  year    = {2012},
  doi     = {10.1007/s11433-012-4788-4},
  eprint  = {1007.3618},
  archivePrefix = {arXiv}
}

@article{FigueroaOFarrill2019,
  author  = {Figueroa-O'Farrill, Jos{\'e} and Prohazka, Stefan},
  title   = {{Spatially Isotropic Homogeneous Spacetimes}},
  journal = {Journal of High Energy Physics},
  volume  = {2019},
  number  = {1},
  pages   = {229},
  year    = {2019},
  doi     = {10.1007/JHEP01(2019)229},
  eprint  = {1809.01224},
  archivePrefix = {arXiv},
  primaryClass = {hep-th}
}

@article{Grosvenor2018,
  author  = {Grosvenor, Kevin T. and Hartong, Jelle and Keeler, Cynthia and Obers, Niels A.},
  title   = {{Homogeneous Nonrelativistic Geometries as Coset Spaces}},
  journal = {Classical and Quantum Gravity},
  volume  = {35},
  number  = {17},
  pages   = {175007},
  year    = {2018},
  doi     = {10.1088/1361-6382/aad0f9},
  eprint  = {1712.03980},
  archivePrefix = {arXiv},
  primaryClass = {hep-th}
}

@book{Einstein1922MeaningRelativity,
  author    = {Einstein, Albert},
  title     = {{The Meaning of Relativity}},
  note      = {Four lectures delivered at Princeton University, May 1921. Translated by Edwin Plimpton Adams},
  address   = {London},
  publisher = {Methuen \& Co.},
  year      = {1922}
}

@article{Guo2007InertiaClosedUniverse,
  author        = {Guo, Han-Ying},
  title         = {{On Principle of Inertia in Closed Universe}},
  journal       = {Physics Letters B},
  volume        = {653},
  number        = {1},
  pages         = {88--94},
  year          = {2007},
  doi           = {10.1016/j.physletb.2007.05.006},
  eprint        = {hep-th/0611341},
  archivePrefix = {arXiv},
  primaryClass  = {hep-th}
}

\appendix
\renewcommand{\theequation}{A.\arabic{equation}}
\setcounter{equation}{0}
\section{Derivation of Fractional-Linear Transformations}

In this appendix, we provide a detailed derivation of the fractional-linear transformations introduced in Section 1.1. Starting from the invariance condition of the quadratic form, we determine the block components of the five-dimensional linear transformations and derive their induced action on the four-dimensional projective coordinates.

Let
\[
g = \begin{pmatrix}
D & c \\
b^T & a 
\end{pmatrix}
\]
be a linear transformation preserving the quadratic form \(Q_\epsilon\), so that
\[
g^T Q_\epsilon g = Q_\epsilon.
\]
Substituting the block-matrix expressions into this condition gives the following relations:
\begin{equation}\label{eq:relations}
\begin{aligned}
D^T \mathcal J D + \epsilon b b^T &= \mathcal J \\
D^T \mathcal J c + \epsilon b a &= 0 \\
c^T \mathcal J c + \epsilon a^2 &= \epsilon.
\end{aligned}
\end{equation}

Setting \( x_0 = l D^{-1} c \) and solving Eqs. \eqref{eq:relations} under the condition $a > 0$, we obtain
\[
\begin{aligned}
a & = \frac 1 { \sigma_\epsilon^{1/2}(x_0)}, \\
b &= - \epsilon l^{-1} a \mathcal J x_0, \\
c & = l^{-1} D x_0, \\
D & = L \left[ I - \frac{\epsilon l^{-2} x_0 x_0{}^T \mathcal J}{\sigma_\epsilon^{1/2} (x_0) \left( 1 + \sigma_\epsilon^{1/2}(x_0) \right) } \right], \qquad L \in O(1, 3), 
\end{aligned}
\]
where
\[
\sigma_\epsilon(x_0) = 1 + \epsilon l^{-2} x_0{}^T \mathcal J x_0.
\]
The condition \(a>0\) selects the positive branch and ensures that \(\sigma_\epsilon(x_0)>0\), so that the parametrization in terms of \(x_0\) is well defined.

For physical reasons, we further restrict \(L\) to the identity component of \(SO(1,3)\), corresponding to proper and orthochronous Lorentz transformations.

To derive the induced transformation in the four-dimensional projective coordinates, recall that
\[
x^\mu=l\frac{\xi^\mu}{\xi^4}.
\]
Under the five-dimensional linear transformation \(\xi'=g\xi\), the components transform as
\[
\begin{aligned}
\xi'^\mu &= D^\mu{}_\nu\xi^\nu+c^\mu\xi^4,\\
\xi'^4 &= b^T\xi+a\xi^4.
\end{aligned}
\]
Consequently, the induced transformation of the projective coordinates is
\[
x'=\frac{Dx+lc}{l^{-1}b^Tx+a}.
\]

Substituting the expressions for \(b\), \(c\), and \(a\) derived above, we obtain
\[
\begin{aligned}
x'
&=\frac{D(x+x_0)}
{a-\epsilon l^{-2}a x_0{}^T\mathcal Jx}\\
&=\sigma_\epsilon^{1/2}(x_0)
\sigma_\epsilon^{-1}(x_0,x)D(x+x_0),
\end{aligned}
\]
where
\[
\sigma_\epsilon(x_0,x)
=1-\epsilon l^{-2}x_0{}^T\mathcal Jx.
\]
This completes the derivation of the fractional-linear transformations.

\end{document}